\documentclass{iopconfser}
\usepackage{graphicx}
\usepackage[colorlinks=true, linkcolor=blue, citecolor=blue, urlcolor=blue]{hyperref}
\usepackage[backend=biber, style=numeric, sorting=none, maxbibnames=99, giveninits=true]{biblatex}
\renewbibmacro{in:}{}
\usepackage{amssymb}
\newcommand{\add}[1]{}
\begin{document}
\title{Strain-driven drop breakup in turbulence}
February 5, 2026
\author{Ianto Cannon$^{1}$, Daniel Mor\'on$^{1}$, Alberto Vela-Mart\'in$^{2}$ and Marc Avila$^{1,3}$}
\affil{$^1$ZARM Center of Applied Space Technology and Microgravity, University of Bremen, Germany}
\affil{$^2$Department of Aerospace Engineering, Universidad Carlos III de Madrid, Spain}
\affil{$^3$MAPEX Center for Materials and Processes, University of Bremen, Germany.}
\email{\href{mailto:ianto.cannon@zarm.uni-bremen.de}{ianto.cannon@zarm.uni-bremen.de}}
\begin{abstract}
We investigate the mechanisms of drop breakup in homogeneous isotropic turbulence using 200 direct numerical simulations at Taylor microscale Reynolds number $\mathrm{Re}_\lambda = 58$ and Weber number $\mathrm{We} = 1.82$. We characterise three distinct stages in drop evolution: equilibration, dynamic equilibrium, and breakup. The survival likelihood follows an exponential decay with rate $\kappa = 0.24/t_d$, where $t_d$ is the eddy turnover time at the drop diameter $d$. Analysis of the turbulent strain field reveals that breakup is preceded by high-intensity extensional strain events occurring approximately $1.0t_d$ before fragmentation. During this critical period, the drop's principal axis aligns strongly with the extensional direction of the flow, reaching a maximum length of $3.68d$ at breakup. The drop's deformation response to the straining flow exhibits a time lag of $0.122t_d$. These results provide new insights into the coupling between turbulent strain and interfacial dynamics, thereby paving the way for the development of accurate reduced-order models of drop breakup.
\end{abstract}

\section{Introduction}
Emulsions—dispersions of immiscible liquid drops in a carrier fluid—are ubiquitous in nature and industry, appearing in applications ranging from food processing~\parencite{hakansson19emulsion} and pharmaceutical manufacturing~\parencite{schultz04highpressure} to ocean waves~\parencite{deane02scale} and rain formation~\parencite{villermaux09singledrop}. Understanding how these drops break apart in turbulent flows is crucial for controlling product quality, optimising industrial processes, and predicting future global warming~\parencite{brooks18marine}. Despite a century of research, the detailed temporal dynamics linking turbulent strain fields to drop deformation and eventual fragmentation remain incompletely understood~\parencite{ni24deformation}.

In turbulent flows, drop breakup represents a competition between inertial forces that deform the drop and capillary forces that resist deformation. This balance is captured by the Weber number~\parencite{hinze55fundamentals}:
\begin{equation}\label{eq_we}
\mathrm{We} = \frac{\rho u_d^2 d}{\sigma} = \frac{\rho \epsilon^{2/3} d^{5/3}}{\sigma} = 1.82,
\end{equation}
where the second equality assumes Kolmogorov's inertial scaling $u_d=\epsilon^{1/3} d^{1/3}$~\parencite{kolmogorov41local} for velocity fluctuations $u_d$ at the drop diameter $d$. Here, $\rho$ denotes fluid density, $\epsilon$ the turbulent energy dissipation rate, and $\sigma$ the surface tension. We investigate a Weber number of 1.82, which is sufficiently low to observe the interaction of inertial and capillary forces while still observing drop breakups.

\add{1.2 \& 2.1}In addition to the Weber number, drop deformation and breakup are governed by the Ohnesorge number, which characterises the relative importance of the viscous dissipation time $t_\nu=d^2/\nu$ to the capillary oscillation time $t_\sigma=\sqrt{\rho d^3/\sigma}$, where $\nu$ is the kinematic viscosity of the drop. Defined as $\mathrm{Oh}=t_\sigma/t_\nu$, the Ohnesorge number quantifies the damping of interfacial motion due to internal viscous stresses. Whereas low-$\mathrm{Oh}$ drops respond elastically to turbulent forcing, exhibiting prolonged shape oscillations and capillary--inertial breakup dynamics, high-$\mathrm{Oh}$ drops deform more sluggishly, with viscous dissipation suppressing oscillations and altering the critical conditions for fragmentation. Recent reviews~\parencite{ni24deformation} highlight that we must consider both $\mathrm{We}$ and $\mathrm{Oh}$ to fully describe breakup pathways in turbulence, particularly when comparing drops with different density and viscosity to the carrier fluid. Oscillations of drop and bubble interfaces in turbulence have been studied in detail by~\textcite{riviere24bubble} and~\textcite{deberne24breakup}, respectively.

At the present Ohnesorge number, $\mathrm{Oh}=0.00896$, viscous dissipation acts on timescales much longer than the capillary oscillation time and thus provides only weak damping of interfacial motion. In this low-$\mathrm{Oh}$ regime, deformation energy injected by turbulent straining is removed primarily through inertial transfer to smaller scales in the turbulent cascade, which we may interpret as an effective \emph{eddy viscosity}. For oscillating droplets with internal turbulent flow, this eddy viscosity has been measured to be $2$--$8$ times larger than the kinematic viscosity~\parencite{xiao21impact}. Consistent with this picture, at sufficiently low Ohnesorge numbers the breakup rate becomes independent of the kinematic viscosity~\parencite{vela-martin22memoryless}. \add{1.3}In our study, we focus on a single combination of Weber and Ohnesorge numbers and simulate drops with the same density and viscosity as the carrier fluid, leaving systematic parametric investigations to future work.

\subsection{Drop breakup in laminar flows}
The study of interfacial instabilities dates back to~\add{3.1}\textcite{plateau73statique} and~\textcite{rayleigh78instability}, who demonstrated that cylindrical liquid columns are unstable to long-wavelength perturbations due to surface tension. This Rayleigh-Plateau instability provides a baseline for understanding drop elongation and fragmentation. Building on this foundation, \textcite{taylor34formation} established the existence of a critical capillary number $\mathrm{Ca} = \rho\nu S/\sigma$ (where $\nu$ is kinematic viscosity and $S$ is shear rate) above which drops break in pure extensional flows. This critical value depends strongly on the viscosity ratio between the drop and carrier fluid. \textcite{stone89influence} extended this analysis to time-dependent flows, revealing how unsteady shear affects the breakup threshold and providing insights into transient deformation processes relevant to turbulent environments.

\subsection{Drop breakup in turbulent flows}
The scaling arguments of \textcite{hinze55fundamentals} and \textcite{kolmogorov49breakage} established the fundamental length scale—now known as the Hinze scale—of the largest drop that can resist breakup in turbulent flow. \textcite{coulaloglou77description} advanced this framework by assuming that breakup occurs when turbulent energy fluctuations exceed the drop's surface energy $\Sigma=\sigma A$ (where $A$ is drop area) and that these fluctuations follow an exponential probability distribution. They derived the breakup rate:
\begin{equation}\label{eq_tavlar}
\kappa = \kappa_\infty e^{-\mathrm{We}_c/\mathrm{We}},
\end{equation}
where $\mathrm{We}_c$ is the characteristic Weber number and $\kappa_\infty$ is the asymptotic breakup rate.

Recent experimental and computational advances have shed light on the breakup process. \textcite{qi22fragmentation} showed that bubble breakup in turbulence can be accurately modelled by considering the fraction of energetic turbulent eddies. \textcite{jackiw21aerodynamic} and \textcite{villermaux20fragmentation} reported that the final stage of drop breakup in high-speed air streams is due to the Rayleigh-Plateau instability, while \textcite{riviere22capillary} showed that this instability produces the $d^{-3/2}$ scaling observed in the size distribution of broken bubbles. \textcite{hakansson22criterion} identified a "point of no return" when the pressure deficit in a developing neck makes breakup inevitable, even if external forcing ceases. \textcite{perrard21bubble} measured critical deformation thresholds in turbulent bubble breakup, while \textcite{zhou21modeling} examined the relevant timescales. Experimental investigations by \textcite{masuk21orientational} and \textcite{qi24breaking} characterised drop orientation dynamics in turbulence and measured lifetimes before breakup, revealing the importance of alignment between drop elongation and flow strain. \textcite{deberne24breakup} provided detailed measurements of equilibration, oscillation, and breakup stages, confirming the multi-stage nature of the process.

The present work builds on the studies of \textcite{vela-martin21deformation} and \textcite{vela-martin22memoryless}, two of whose authors are co-authors of the current paper. In \textcite{vela-martin21deformation}, an analytical connection was established between vortical structures in turbulent flow and the local strain rate responsible for stretching the drop interface. Their subsequent large-scale simulation campaign~\parencite{vela-martin22memoryless}, involving thousands of individual simulations, confirmed the memoryless (Poisson) nature of the breakup process theorised by \textcite{coulaloglou77description}, and provided empirical values for Eq.~\ref{eq_tavlar}: $\mathrm{We}_c = 7.8$ and $\kappa_\infty = 14.8t_d^{-1}$, where $t_d=d/u_d$ is the eddy turnover time at the drop size.

Despite these advances, several fundamental questions remain. While we know that breakup rates depend exponentially on Weber number, the temporal evolution of turbulent flow structures and drop deformation leading to breakup has not been fully characterised. The specific features of the turbulent strain field that trigger breakup, the timescales over which drops respond to these strain events, and the degree of alignment between drop orientation and flow structure all require systematic investigation.

Motivated by this gap, we address three questions:
\begin{enumerate}
\item What are the characteristic timescales governing drop deformation in turbulent flows?
\item What are the timescales associated with the breakup process itself, from the onset of critical deformation to fragmentation?
\item Which features of the local turbulent strain field correlate with breakup events, and how do drops orient relative to these strain structures?
\end{enumerate}

We organise the remainder of this paper as follows. Section~\ref{sec_method} describes our numerical method and simulation parameters. Section~\ref{sec_results} presents energy spectra, breakup rates, drop geometries, and turbulent strain fields. Section~\ref{sec_conclusion} concludes with a summary and discusses implications for multiphase turbulent flows.

\section{Method and setup}\label{sec_method}
\begin{figure}\centering
\setlength{\fboxsep}{0pt}
\fbox{\includegraphics[width=.23\textwidth]{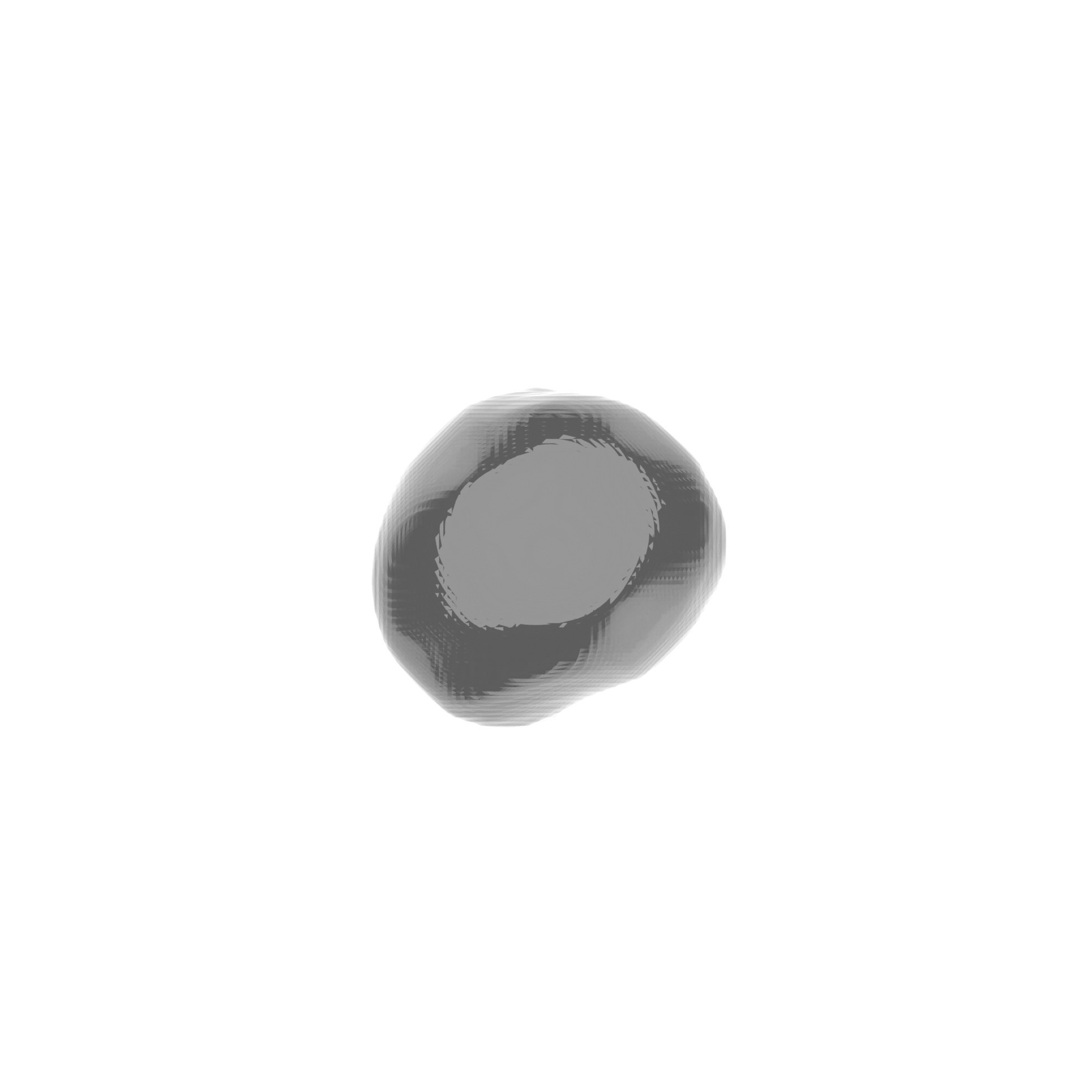}}
\fbox{\includegraphics[width=.23\textwidth]{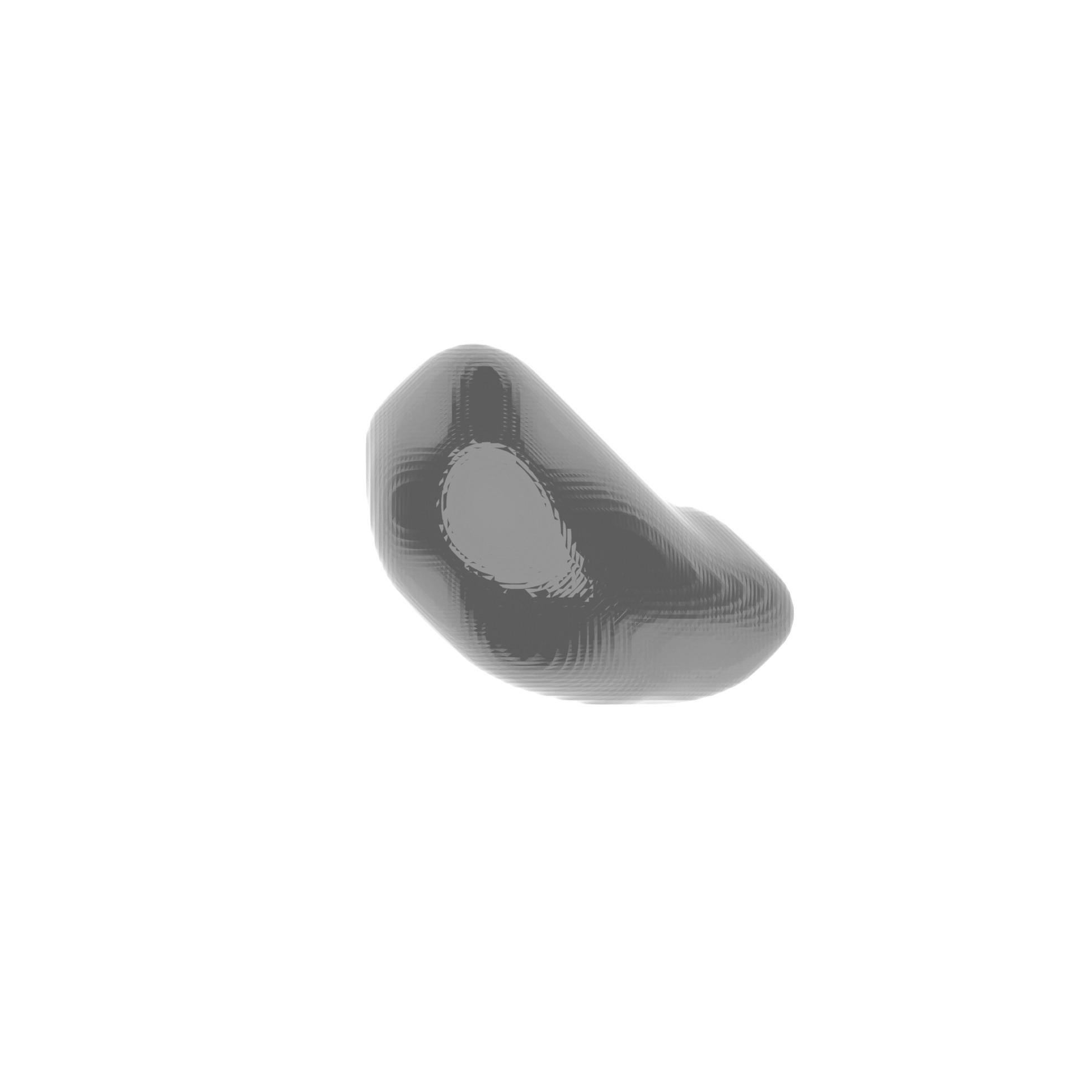}}
\fbox{\includegraphics[width=.23\textwidth]{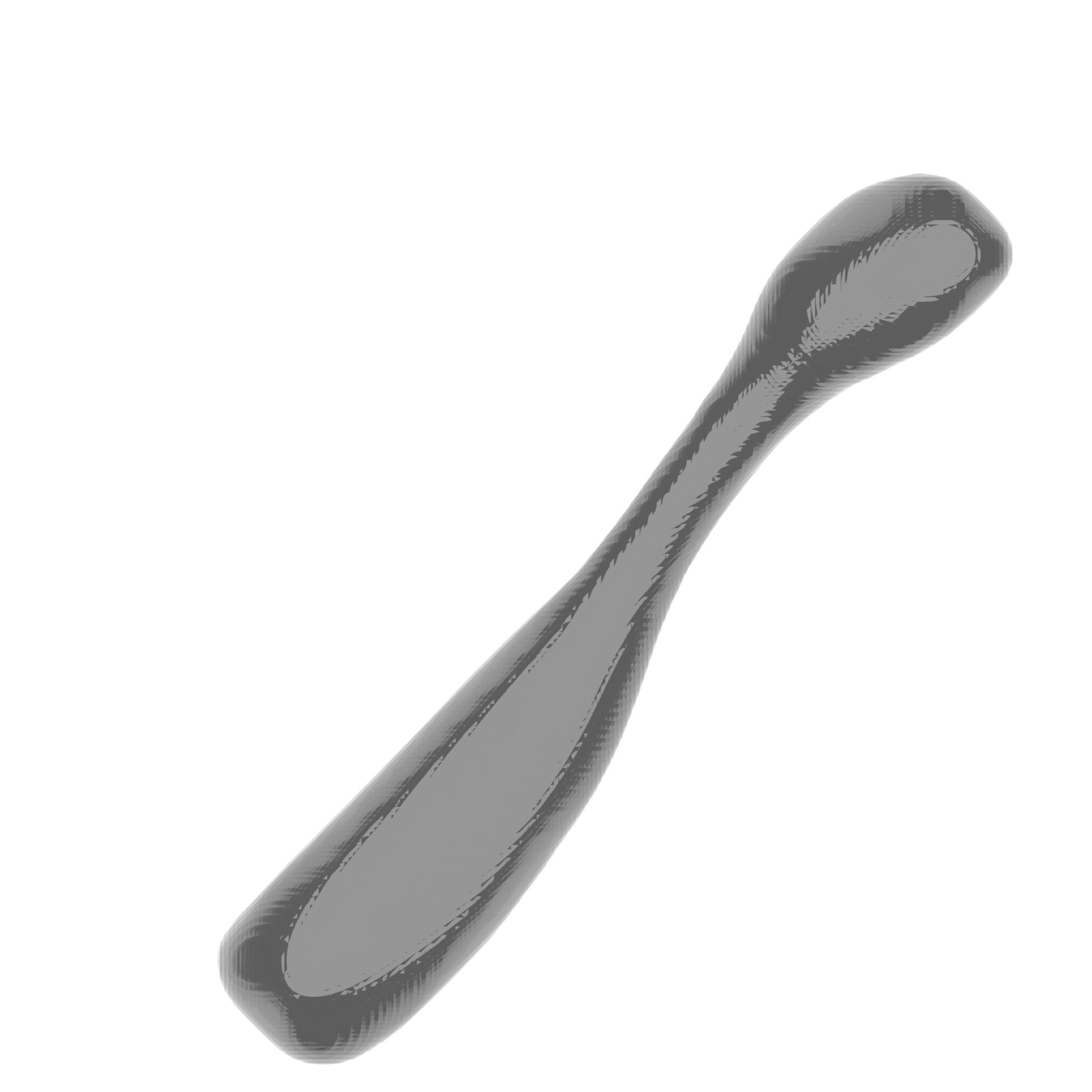}}
\fbox{\includegraphics[width=.23\textwidth]{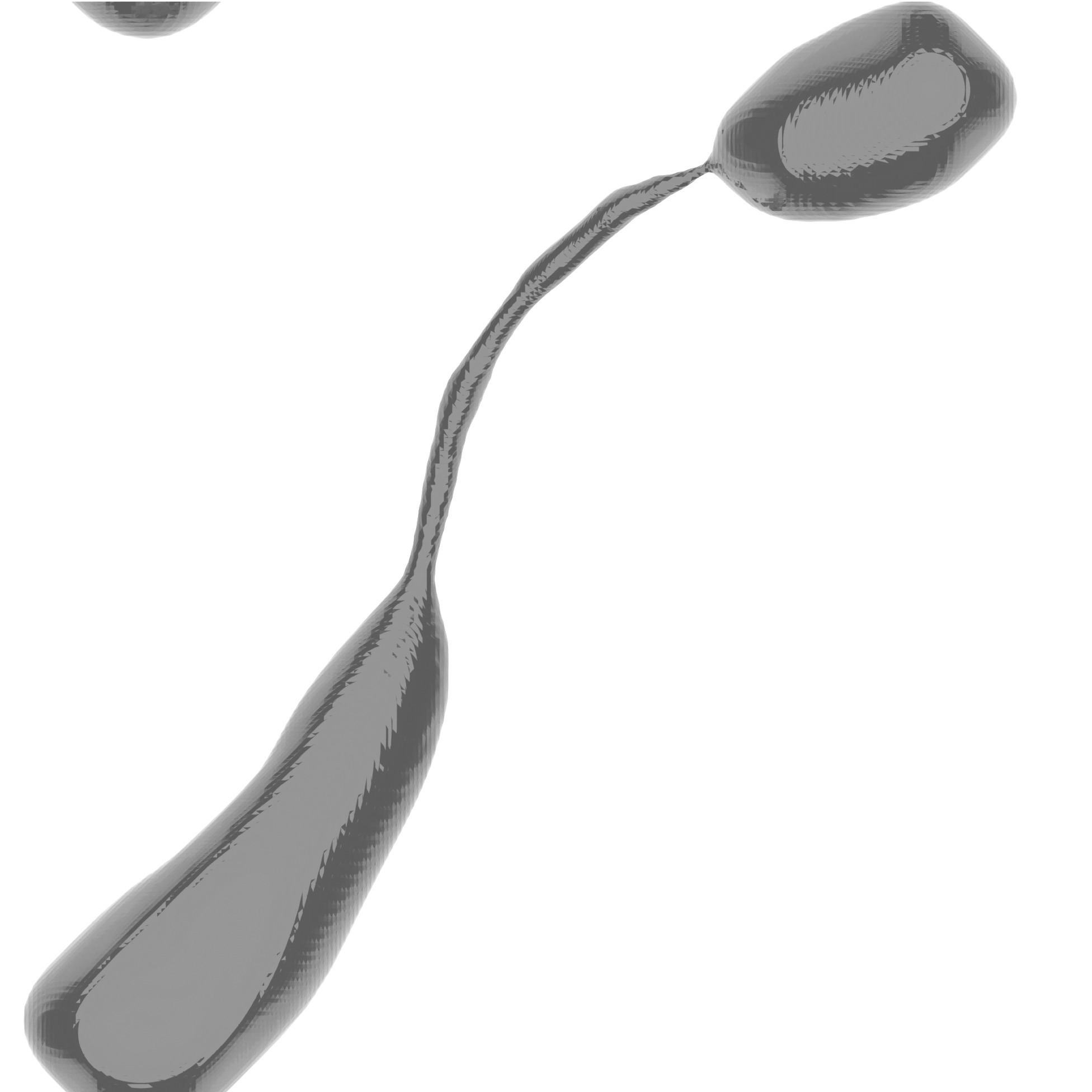}}
\caption{Snapshots of a run with $\mathrm{We}=1.82$. From left to right: just after initialisation ($t=0.03t_d$), during dynamic equilibrium ($t=3.03t_d$), before breakup ($t=4.87t_d$), and at the moment before breakup ($t=5.40t_d\approx t_b$). The black border shows the simulation domain; periodicity is visible in the rightmost snapshot, where the drop is replicated.} 
\label{fig_3d}
\end{figure}

\subsection{Governing equations}
We solve the Navier-Stokes equations in a triperiodic domain of size $L$, describing the velocity $u_i$ of a fluid with uniform density~$\rho$ and kinematic viscosity $\nu$:
\begin{equation}
\rho\partial_t u_i + \rho u_j \partial_j u_i = \rho\nu\partial_{jj}u_i -\partial_i p + \zeta u_i -c\partial_i\phi \label{eq_NS}
\end{equation}
where $p$ is pressure, $\zeta$ is constant energy injection forcing applied to modes with wavenumber $k<4\pi/L$~\parencite{jimenez93structure}, and indices $i,j\in\{1,2,3\}$ denote vector components with repeated indices summed. Incompressibility is enforced by:
\begin{equation}
\partial_i u_i = 0,
\end{equation}
and we simulate two immiscible phases by coupling to the Cahn-Hilliard equations for a scalar field $-1<c<1$~\parencite{jacqmin99calculation}:
\begin{equation}
\partial_t c + u_j \partial_j c = m \partial_{kk} \phi. \label{eq_CH}
\end{equation}
Here, $c = 1$ corresponds to the dispersed phase (drop) and $c = -1$ to the carrier phase. The mobility $m$ controls the relaxation time of the fluid-fluid interface. We model immiscibility between components through the chemical potential:
\begin{equation}
\phi = \beta (c^2 - 1)c - \alpha \partial_{kk} c,
\end{equation}
where $\alpha$ and $\beta$ are model parameters determining the interface thickness $w=4\sqrt{2\alpha/\beta}$ and surface tension $\sigma$. As interface thickness vanishes ($w \to 0$), $\sigma\to\frac{1}{3}\sqrt{8\alpha\beta}$~\parencite{magaletti13sharpinterface}. We express the interface thickness and relaxation time via two dimensionless numbers: the Cahn number $\mathrm{Cn}=d^{-1}\sqrt{\alpha/\beta}$ and Peclet number $\mathrm{Pe}=u' d^2/(m\sqrt{\alpha\beta})$, where $d$ is drop diameter and $u'$ is the root mean square fluid velocity. Following~\textcite{magaletti13sharpinterface}, we choose the optimal balance $\mathrm{Pe}=\frac{1}{3}\mathrm{Cn}^{-1}$ minimizing both interface thickness and relaxation time. Further details on our numerical method for solving the Cahn-Hilliard Navier-Stokes equations can be found in~\textcite{vela-martin21deformation}.

\subsection{Simulation parameters}
\begin{table}
\centering
\caption{\add{3.2}Lengthscales in terms of the domain size $L$.}\label{tab_length}
\begin{tabular}{lrlr}
\textbf{Length} & \textbf{Symbol} & \textbf{Expression} & \textbf{Value} \\
\hline
integral length & $\mathcal{L}$ & $\pi/(2u'^2)\int_0^\infty E(k)k^{-1}\,\mathrm{d}k$ & $0.420L$ \\
Taylor length & $\lambda$ & $\sqrt{15\nu u'^2/\epsilon}$ & $0.100L$ \\
Kolmogorov length & $\eta$ & $(\nu^3/\epsilon)^{1/4}$ & $0.00746L$ \\
drop diameter & $d$ & --- & $0.300L$ \\
Hinze scale~\parencite{hinze55fundamentals} & $d_H$ & $0.725(\sigma/\rho)^{3/5}\epsilon^{-2/5}$ & $0.169L$ \\
\end{tabular}
\end{table}

\begin{table}
\centering
\caption{\add{3.2}Timescales in terms of the large eddy turnover time $T=L/u'$.}\label{tab_time}
\begin{tabular}{lrlr}
\textbf{Time} & \textbf{Symbol} & \textbf{Expression} & \textbf{Value} \\
\hline
inertial time & $t_d$ & $d/u_d$ & $0.304T$ \\
capillary time & $t_\sigma$ & $\sqrt{\rho d^3/\sigma}$ & $0.375T$ \\
viscous time & $t_\nu$ & $d^2/\nu$ & $41.8T$ \\
Kolmogorov time & $t_\eta$ & $\sqrt{\nu/\epsilon}$ & $0.0259T$ \\
output interval & --- & --- & $0.0303T$ \\
simulation duration & --- & --- & $6.00T$ \\
\end{tabular}
\end{table}

\begin{table}
\centering
\caption{\add{3.2}Dimensionless numbers characterizing the setup.}\label{tab_number}
\begin{tabular}{lrlr}
\textbf{Quantity} & \textbf{Symbol} & \textbf{Expression} & \textbf{Value} \\
\hline
Taylor-scale Reynolds number & $\mathrm{Re}_\lambda$ & $u'\lambda/\nu$ & $58.0$ \\
normalized dissipation & --- & $\epsilon \mathcal{L}/u'^3$ & $1.35$ \\
Weber number & $\mathrm{We}$ & $\rho u_d^2 d/\sigma$ & $1.82$ \\
Ohnesorge number & $\mathrm{Oh}$ & $\nu\sqrt{\rho/(\sigma d)}$ & $0.00896$ \\
drop Reynolds number & $\mathrm{Re}_d$ & $u_d d/\nu$ & $138$ \\
number of realizations & --- & --- & $200$ \\
\end{tabular}
\end{table}

Equations~\ref{eq_NS}--\ref{eq_CH} are solved on a graphical processing unit (GPU) using a pseudospectral method with $256^3$ grid points. A de-aliasing procedure is employed to remove spurious interactions of discretised nonlinear terms, retaining only $(256\times2/3)^3$ modes when projecting into Fourier space, so that the maximum resolved wavenumber is $K=2\pi N/(3L)$. The flow is maintained in a statistically stationary state by adjusting the forcing coefficient $\zeta$ such that the total kinetic energy injected per unit time $\epsilon$ is constant. This constant is chosen to ensure adequate numerical resolution, quantified by $K\eta=4$, where $\eta=(\nu^3/\epsilon)^{1/4}=0.00746L$ is the Kolmogorov length scale. 

The resulting turbulent flow has a Taylor microscale Reynolds number $\mathrm{Re}_\lambda=\lambda u'/\nu=58.0$, where $\lambda=\sqrt{15\nu u'^2/\epsilon}=0.100L$ is the Taylor microscale, and $u'$ is the root-mean-square velocity fluctuation. The integral length scale is $\mathcal{L}=0.420L$, and the normalized dissipation is $\eta\mathcal{L}/u'^3=1.35$.

After initialisation and once the flow reaches a statistically stationary state, we add a single spherical drop of diameter $d = 0.3L$. This introduces \add{2.3}three important time scales that govern drop deformation:
\begin{enumerate}
\item the inertial time $t_d = d/u_d = 0.304T$ is the turnover time of turbulent eddies of size $d$, which sets the correlation time of the inertial forces acting on the drop;
\item the capillary time $t_\sigma = 0.375T$ is the period of interfacial oscillations of the largest deformation mode~\parencite{lamb16hydrodynamics}.
\item the viscous time $t_\nu = d^2/\nu = 41.8T$ is the time required for viscosity to dissipate velocity fluctuations on the scale of the drop;
\end{enumerate}
The inertial and capillary time scales are of the order of one in our system, ensuring that the deformation and breakup dynamics are representative of a real-life setup with competing physical effects. In contrast, the viscous time scale is two orders of magnitude larger, allowing us to neglect viscous effects in our analysis. A full parametric exploration of these three timescales is required to disentangle their contributions, which we do not attempt here. In all figures except figure~\ref{fig_spec}, we nondimensionalise time using the inertial scale $t_d$, as it has been identified as a dominant timescale for drop deformation in turbulent flows~\parencite{ni24deformation,vela-martin22memoryless,riviere24bubble,qi24breaking}.

\add{2.2}To add the drop, we follow the injection procedure of \textcite{vela-martin22memoryless}, in which only the indicator function defining the spherical interface is overwritten while the velocity and pressure fields are left unchanged. The inner velocity of the drop is therefore initially equal to that of the surrounding fluid. To ensure statistical independence between realisations, we insert the drop at times separated by $2T$ and verified that the corresponding turbulent fields are uncorrelated at the moments of injection.

To properly resolve the temporal scales involved in drop breakup, we save the full three-dimensional velocity field $u_i$ and phase field $c$ every $0.0303t_d$, and run a flood-fill algorithm~\parencite{newman79principles} to detect the occurrence of breakup. Each simulation terminates as soon as breakup is detected or after $6t_d$ if no breakup occurs. To obtain reliable statistics of the inherently chaotic process of drop breakup in turbulence, we repeat the simulation 200 times with different initial turbulent flow fields. We summarise the values of the relevant length scales, timescales, and dimensionless numbers used in the study in tables~\ref{tab_length}, \ref{tab_time}, and~\ref{tab_number}.

\section{Results}\label{sec_results}
\subsection{Drop breakup rate}
\begin{figure}\centering
  \includegraphics[width=\textwidth]{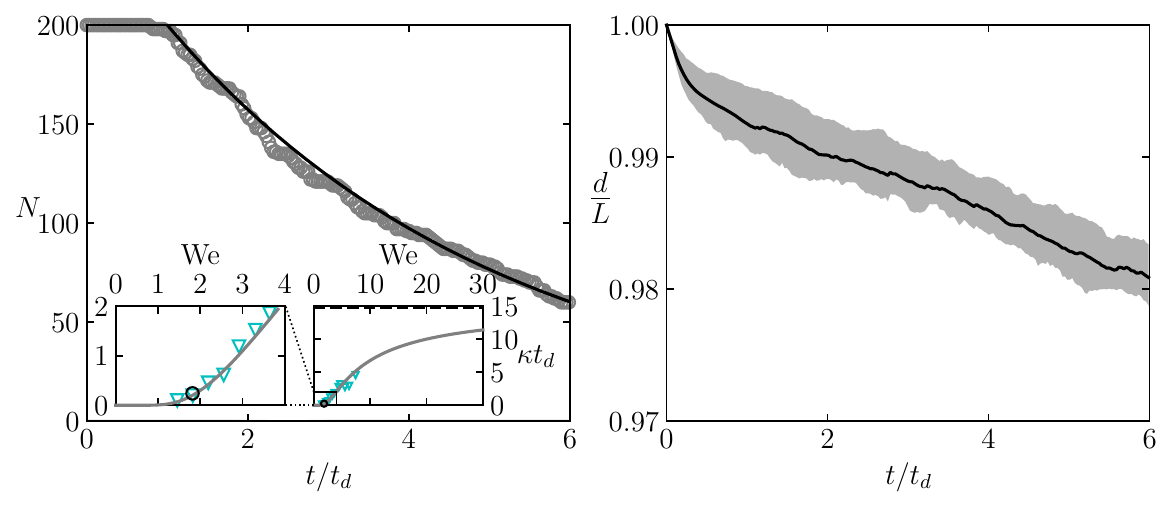}
  \caption{Survival of drops and mass leakage as a function of time. Left: We show the number $N$ of runs with unbroken drops with empty grey circles. The solid black line is an exponential fit $N=200e^{\kappa(t_0-t)}$ with equilibration time $t_0=1.0t_d$ and breakup rate $\kappa=0.24/t_d$ shown in the inset. The cyan triangles and grey line in the inset show measurements and fit $\kappa t_d=14.8e^{-7.8/\mathrm{We}}$ from \textcite{vela-martin22memoryless}. The inset on the right shows a wider view with asymptotic rate $\kappa_\infty=14.8/t_d$ as a black dashed line. Right: the equivalent diameter $d=(6V/\pi)^{1/3}$ over time; the black line is the mean over the ensemble of unbroken drops and the grey region is the interquartile range. We normalise time by the eddy turnover time $t_d$ at the drop scale.} 
\label{fig_survival}
\end{figure}

Figure~\ref{fig_survival} shows the fraction of unbroken drops remaining at time $t$. After six eddy turnover times, 60 of the initial 200 drops remain unbroken. The survival curve exhibits two distinct regimes. First, an initial equilibration period of duration $t_0 \approx 1.0t_d$ occurs, during which initially spherical drops deform but rarely break. Second, an exponential decay in survival probability:
\begin{equation}
N(t) = \left\{
\begin{array}{ll}
N_0, & 0 \le t < t_0,\\
N_0 e^{\kappa(t_0-t)}, & t_0 \le t.
\end{array}
\right.
\end{equation}
The inset of Fig.~\ref{fig_survival} demonstrates that our measured breakup rate $\kappa=0.240/t_d$ agrees well with the fit by~\textcite{vela-martin22memoryless}:
\begin{equation}\label{eq_memoryless}
\kappa t_d= 14.8 e^{-7.8/\mathrm{We}}.
\end{equation}
The time range $t_d\leq t<4t_d$ shows exponential decay of survival probability with more than half of the runs remaining unbroken; hence, this is the range in which we perform our spectral analysis in section~\ref{sec_spec}.

\subsection{Mass leakage}
Mass leakage is a well-documented issue with the phase-field method~\parencite{soligo21turbulent}. The right panel of Fig.~\ref{fig_survival} shows that the equivalent diameter of our drops falls by $2\%$ throughout the $6t_d$ of simulation. Hence, the Weber number effectively decreases over time as the drop shrinks, reaching $\mathrm{We}=1.82\times0.98^{3/5}=1.80$. We limit our investigation to six eddy turnover times to keep this error within reasonable bounds.

\subsection{Energy spectra}\label{sec_spec}
\begin{figure}\centering
  \includegraphics[width=\textwidth]{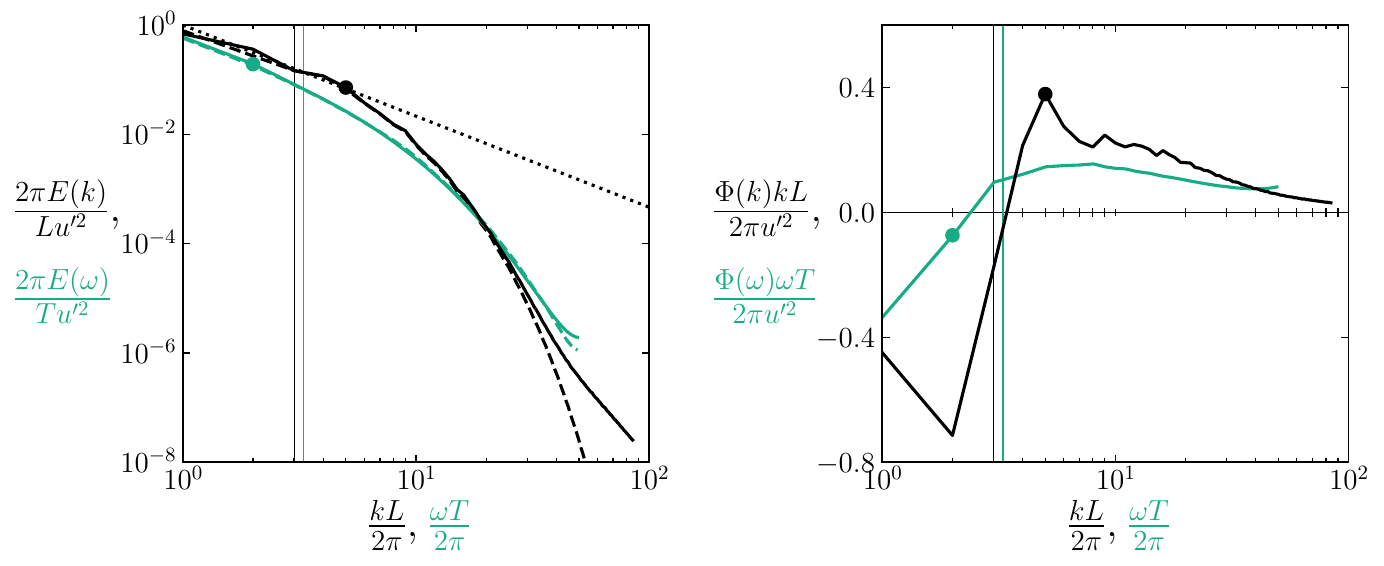}
  \caption{\add{1.1}Spectral analysis of fluid kinetic energy and its coupling to the interface. 
Left: Energy spectra in wavenumber space $E(k)$ (black) and frequency space $E(\omega)$ (green). Solid lines correspond to simulations with a drop, while dashed lines show the single-phase flow. The dotted line indicates Kolmogorov $k^{-5/3}$ scaling. 
Right: Spectral distribution of the work done by surface tension, $\Phi(k)$ (black) and $\Phi(\omega)$ (green dotted). 
In both panels, spectra are nondimensionalized using the root-mean-square velocity $u'$, domain size $L$, and large-eddy turnover time $T$. Vertical black lines indicate the wavenumber $2\pi/d$ corresponding to the drop diameter, and vertical green lines mark the eddy turnover frequency $2\pi/t_d$ at that scale. Black circles denote the Hinze scale $2\pi/d_H$, while green circles indicate the capillary frequency $2\pi/t_\sigma$.}
\label{fig_spec}
\end{figure}

To understand the temporal and spatial scales characterising drop-turbulence interaction, we compute both wavenumber and frequency spectra of the turbulent velocity field. Following \textcite{clarkdileoni15spatiotemporal}, we calculate the four-dimensional Fourier transform:
\begin{equation}\label{eq_fourier}
\tilde{u_i}(k_1,k_2,k_3,\omega) = \int_{t=t_d}^{4t_d} \int_0^L \int_0^L \int_0^L H(t)u_i(x_1,x_2,x_3,t)e^{\mathrm{i}k_j x_j -\mathrm{i}\omega t}\,\mathrm{d}x_1\,\mathrm{d}x_2\,\mathrm{d}x_3\,\mathrm{d}t,
\end{equation}
where $\mathrm{i}=\sqrt{-1}$ is the imaginary unit and the Hann window:
\begin{equation}\label{eq_hann}
H(t)=\sin^2\frac{\pi(t-t_d)}{3t_d}
\end{equation}
ensures periodicity over the record length $t_d\leq t<4t_d$. We obtain the frequency spectrum by integrating over all wavenumbers up to the maximum wavenumber $K=2\pi N/(3L)$:
\begin{equation}
E(\omega) = \left\langle\frac{\rho}{2}\int_{-K}^{K} \int_{-K}^{K} \int_{-K}^{K} \tilde{u}_i(k_1,k_2,k_3,\omega) \tilde{u}_i^*(k_1,k_2,k_3,\omega) \,\mathrm{d}k_1\,\mathrm{d}k_2\,\mathrm{d}k_3\right\rangle,
\end{equation}
where angled brackets represent an average over the ensemble of drops that do not break before $t=4t_d$. The wavenumber spectrum follows from integrating over all frequencies up to the Nyquist frequency $\omega_N=16.5/t_d$ and over spherical shells in $k$-space:
\begin{equation}
E(k) = \left\langle\frac{\rho}{2}\int\!\!\!\int_{k_i k_i=k^2}\int_{-\omega_N}^{\omega_N}\tilde{u_i}(k_1,k_2,k_3,\omega)\tilde{u_i}^*(k_1,k_2,k_3,\omega) \,\mathrm{d}\omega\,\mathrm{d^2}k\right\rangle.
\end{equation}

The left panel of Fig.~\ref{fig_spec} displays the energy spectra. The wavenumber spectrum closely follows Kolmogorov inertial-range scaling, $E(k)\propto k^{-5/3}$~\parencite{kolmogorov41local}, over nearly a decade before viscous dissipation dominates at small scales. \add{1.1}Compared to the single-phase flow, the presence of the drop leads to a modest increase in energy at small scales. Since the drop diameter $d$ lies well within the inertial range, viscous effects can be safely neglected in the present study. Consistent with this, \textcite{vela-martin22memoryless} showed that the breakup rate follows Eq.~\ref{eq_tavlar} over a wide range of Reynolds numbers, $31<\mathrm{Re}_\lambda<96$. The frequency spectrum closely collapses onto the wavenumber spectrum when frequencies are scaled by the large-eddy turnover time $T=L/u'$. This correspondence, previously observed in single-phase homogeneous isotropic turbulence by \textcite{clarkdileoni15spatiotemporal}, is reminiscent of Taylor’s frozen-flow hypothesis with an effective advection velocity equal to the root-mean-square velocity $u'$. The highest frequencies shown correspond to the Nyquist limit of our sampling, demonstrating that the temporal resolution is sufficient to capture the relevant timescales ($T$, $t_d$, and $t_\sigma$) and fluctuations carrying energy down to $10^{-6}$ of the large-scale value.

The right panel of Fig.~\ref{fig_spec} shows how the drop exchanges energy with the turbulent flow. We compute the spectral distribution of the rate $\Phi = - u_i c\partial_i\phi$ of work done by the surface tension force $-c\partial_i\phi$ on the fluid. Both wavenumber and frequency spectra show that drops absorb energy from large, low-frequency eddies (negative $\Phi$ at low $k$ and $\omega$) and return energy to small, high-frequency eddies (positive $\Phi$ at high $k$ and $\omega$). The crossover occurs at a similar length scale to the drop diameter $d$ and a similar timescale to the inertial time $t_d$. This is the same behaviour observed with solid spherical particles in turbulence~\parencite{chiarini24finitesize,cannon24spheres}, and it is plausible that for a population of many drops in turbulence, this will lead to a crossover near the Hinze diameter, as observed by~\textcite{crialesi-esposito23interaction, cannon24morphology}.

\subsection{Drop surface area}
\begin{figure}\centering
 \includegraphics[width=\textwidth]{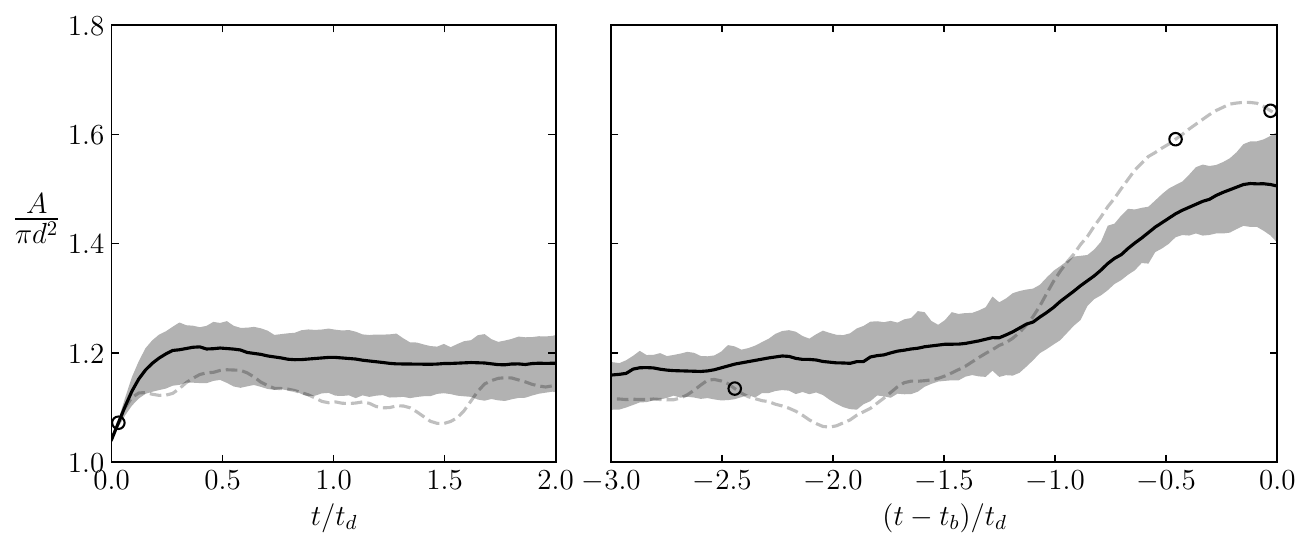}
 \caption{Evolution of drop surface area during equilibration and breakup. Left: Area growth from the initial spherical shape, with the final $1.5t_d$ of each run omitted to exclude breakup effects. Right: Area evolution before breakup at time $t_b$, excluding the initial $t_d$ of each run to avoid initialisation effects. In both panels, solid lines show ensemble means, shaded regions indicate interquartile ranges, and the dashed line with empty circles corresponds to snapshots in Fig.~\ref{fig_3d}.} 
\label{fig_area}
\end{figure}

We divide a drop's life in turbulent flow into three distinct stages, each characterised by different area dynamics:
\begin{enumerate}
  \item \textbf{Equilibration} ($0\le t<t_0$): The drop deforms from its initial spherical shape as it first encounters turbulent eddies.
  \item \textbf{Dynamic equilibrium} ($t_0\le t\lesssim t_b - 1.5t_d$): Turbulent eddies continually deform the interface while surface tension restores the shape, establishing a statistical steady state where energy absorption and release balance on average.
  \item \textbf{Breakup} ($t_b - 1.5t_d\lesssim t < t_b$): A violent turbulent event stretches the drop beyond recovery, leading to fragmentation into smaller drops.
\end{enumerate}

The left panel of Fig.~\ref{fig_area} shows the drop area during equilibration and dynamic equilibrium (stages 1 and 2). We track the surface area $A(t)$ of each drop from initialisation at $t=0$ through breakup at $t=t_b$ (which varies between runs). To show only stages 1 and 2, we exclude the final $1.5t_d$ from each trajectory $A(t)$ before ensemble averaging. Drops begin nearly spherical (areas slightly exceed $\pi d^2$ due to discretisation on the cubic grid) and reach dynamic equilibrium within approximately one eddy turnover time $t_0\approx t_d$. The average area in the range $t_d<t<1.5t_d$ is $\langle A\rangle=1.18\pi d^2$.

The right panel of Fig.~\ref{fig_area} shows the drop area $A(t)$ during dynamic equilibrium and breakup (stages 2 and 3). Here, we align all $A(t)$ trajectories at their respective breakup times $t_b$ and exclude the first $0<t<t_0$ to remove equilibration effects. Drop areas increase drastically in the \add{2.4}final $1.5$ eddy turnover times $t_d$—or, equivalently, the final $7.5$ Kolmogorov times $t_\eta$—preceding breakup. Breakup occurs when the area is close to its maximum value, $A = 1.51\pi d^2$ at $t=t_b$. This behaviour is in close agreement with the experiments of~\textcite{qi22fragmentation}, who reported a rapid increase in interfacial curvature over approximately six Kolmogorov timescales in the lead up to bubble breakage.

\subsection{Turbulent strain rate}
\begin{figure}\centering
\includegraphics[width=\textwidth]{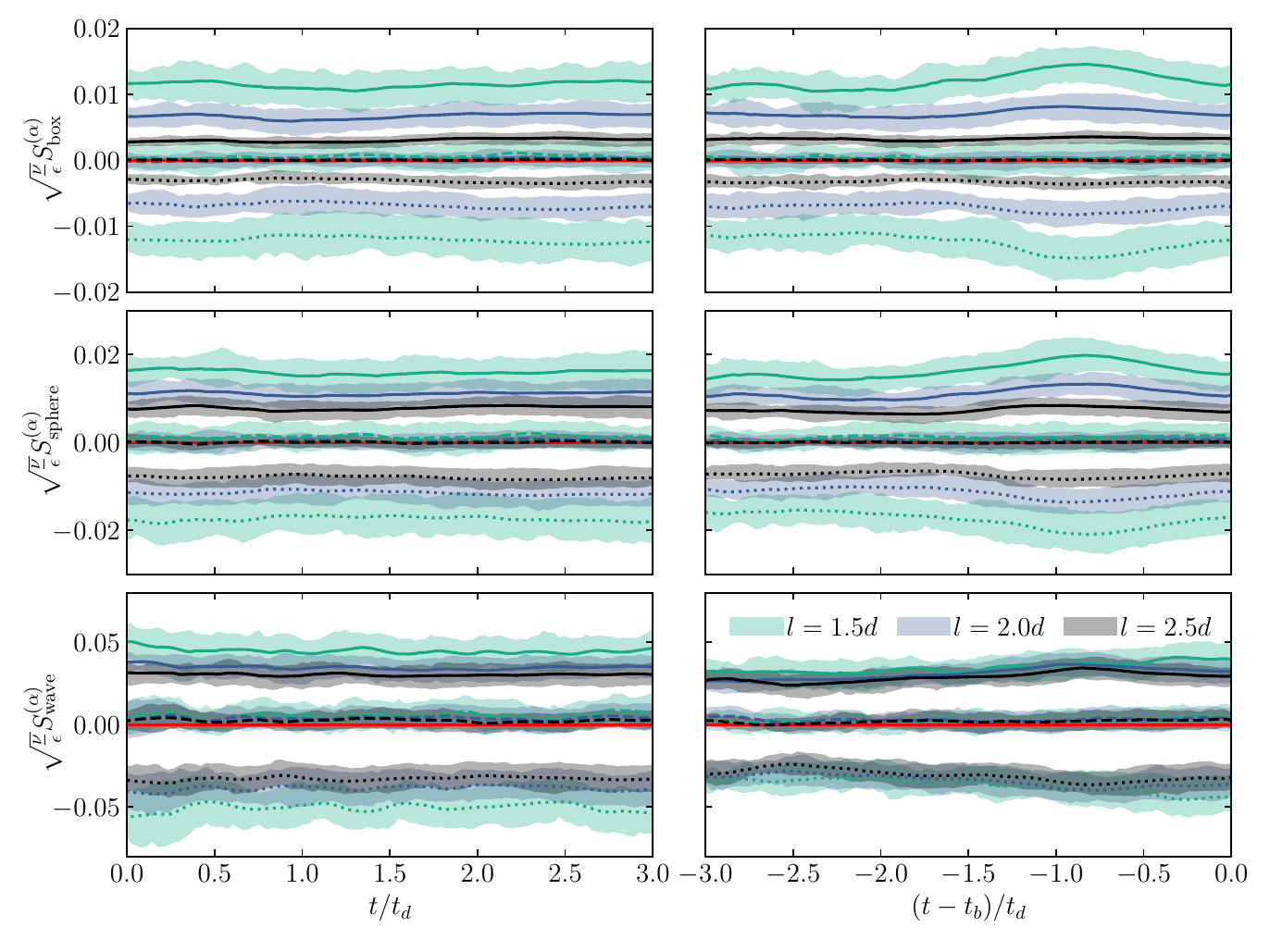}
\caption{\add{1.1}Evolution of the fluid strain rate in single-phase flow (left column) and in the flow surrounding a drop prior to breakup $t_b$ (right column). The strain-rate tensor is evaluated over regions of size $l=1.5d$, $2d$, and $2.5d$ (green, blue, and black). The tensor is decomposed into eigenvalues $S^{(1)}\leq S^{(2)}\leq S^{(3)}$ (dotted, dashed, and solid lines), with interquartile ranges shown by shaded bands. 
Top row: Strain computed from velocity differences across the faces of a box of side length $l$. 
Middle row: Strain averaged within a sphere of diameter $l$. 
Bottom row: Strain obtained from Fourier modes with wavelengths larger than $l$. 
\add{2.7}Red lines indicate $S=0$.}
\label{fig_strain}
\end{figure}

To identify flow features that trigger breakup, we analyse the strain rate $S_{ij}=\frac{1}{2}(\partial_j u_i+\partial_i u_j)$ around the drop. 
To compute the flow structure at the drop scale, we first compute the coarse-grained fluid velocity gradient $A_{ij}=\partial_ju_i$ using three comparable methods described below.

\subsubsection{Box-averaged velocity gradient}
We compute the velocity gradient across faces of a box centred on the drop centroid $\mathbf{c}$. The box has sides of length $l$ aligned with the simulation domain. We compute each component of the velocity gradient tensor as the difference between opposing faces:
\begin{equation}
A_{ij}^\mathrm{box}=\frac{\langle u_i\rangle_{\mathbf{c}+\frac{1}{2}l\hat{\mathbf{x}}_j}-\langle u_i\rangle_{\mathbf{c}-\frac{1}{2}l\hat{\mathbf{x}}_j}}{l},
\end{equation}
where angled brackets denote averages over the box faces \add{2.5}located in the $\pm j$ directions, and $\hat{\mathbf{x}}_j$ is the unit vector in the $j$ direction.

\subsubsection{Sphere-averaged velocity gradient}
Following the approach of \textcite{naso05scale} for single-phase turbulent flows, we compute the velocity-gradient tensor at every grid point in the domain and then obtain its coarse-grained form by averaging over a spherical region of diameter $l$, shown in grey in the middle panel of Fig.~\ref{fig_strain}:
\begin{equation}
A_{ij}^\mathrm{sphere} = \left\langle \frac{\partial u_i}{\partial x_j} \right\rangle_{|\mathbf{x}-\mathbf{c}|<l/2},
\end{equation}
where the angle brackets denote a volume average over the sphere centred on the drop.
Although this average is taken over the entire volume containing the drop, incompressibility ensures that internal fluxes cancel out, so only the fluid fluxes through the spherical surface contribute to $A_{ij}^\mathrm{sphere}$. As a result, discontinuities in material properties at the interface do not affect the computation, provided the drop remains fully enclosed within the averaging region.
This procedure is conceptually similar to the experimental method of \textcite{qi22fragmentation}, who estimated the local velocity-gradient tensor by performing a least-squares fit to tracer-particle motion around a bubble.

\subsubsection{Wavelength-filtered velocity gradient}
The third method \add{2.6}isolates the contribution of large-scale turbulent motions to the strain experienced by the drop by applying a low-pass filter to the velocity field. Specifically, we perform an inverse Fourier transform on the velocity field $\tilde{u}_i$ from Eq.~\ref{eq_fourier}, retaining only modes with wavelengths larger than $l$. The resulting field is then evaluated at the instantaneous drop centroid $\mathbf{c}$,
\begin{equation}
A_{ij}^{\mathrm{wave}} = \int\!\!\!\int\!\!\!\int_{k_m k_m<(2\pi/l)^2} k_j \tilde{u}_i \, \mathrm{e}^{\mathrm{i} k_m c_m}\, \mathrm{d}^3 k.
\end{equation}
By evaluating the filtered velocity gradient at $\mathbf{c}$, we obtain a measure of the large-scale straining acting on the drop, while excluding small-scale fluctuations that are unlikely to produce coherent interfacial deformation.

\subsubsection{Eigenvectors of the strain rate}
For each of the three methods; box, sphere, wave, we then diagonalise the coarse-grained strain tensor ${S_{ij}=\frac{1}{2}A_{ij}+\frac{1}{2}A_{ji}}$ to obtain eigenvalues and normalised eigenvectors:
\begin{equation}
S_{ij}= \hat{s}_i^{(1)}S^{(1)}\hat{s}_j^{(1)} + \hat{s}_i^{(2)}S^{(2)}\hat{s}_j^{(2)} + \hat{s}_i^{(3)}S^{(3)}\hat{s}_j^{(3)},
\end{equation}
where eigenvalues are ordered $S^{(1)}\leq S^{(2)}\leq S^{(3)}$. Incompressibility requires $S^{(1)}+S^{(2)}+S^{(3)}=0$, ensuring that $S^{(1)}\leq 0$ represents compression and $S^{(3)}\geq 0$ represents extension.

\add{2.9}Figure~\ref{fig_strain} shows the evolution of the strain-rate eigenvalues in the single-phase flow, and surrounding a drop in the lead up to breakage. The top row shows strain averaged over box faces, the middle row shows strain averaged over a sphere, and the bottom shows strain obtained from long-wavelength filtering. In all cases, the intermediate eigenvalue $S^{(2)}$ is slightly positive, indicating a biaxial straining flow. Biaxial straining flows are a common feature of incompressible turbulence~\parencite{ashurst87alignment}, and their persistence here suggests that the local strain experienced by the drop remains dominated by the background turbulence.

The presence of the drop produces a slight suppression of the strain relative to the single phase flow, however, all drop laden flows show a pronounced increase in the ensemble-averaged extension rate $S^{(3)}$ approximately one eddy turnover time before breakup. The strains exhibit higher magnitudes at smaller averaging scales $l$, consistent with the spatial intermittency of turbulence observed by~\textcite{naso05scale}. Since all three methods capture a clear peak in strain preceding breakup, they are all suitable for analysing turbulent flow around drops. \add{2.10}However, we use the sphere-averaged velocity gradient method with $l = 2.0d$ to compute strain rates and their eigenvectors for the following analysis of the strain in figures~\ref{fig_align} and~\ref{fig_delay}, as it is independent of the drop orientation and is not restricted to triperiodic domains.

An important check confirms that our breakup mechanism is inertial rather than viscous. The capillary number $\mathrm{Ca}=S^{(3)}\rho\nu d/\sigma$ at maximum strain equals $2.54\times10^{-4}$. This value is four orders of magnitude below the critical capillary number $\mathrm{Ca}_c \approx 0.5$ required for viscous breakup in steady shear~\parencite{taylor34formation}, confirming that inertial forces—not viscous stresses—drive breakup in our turbulent flows.

\subsection{Moment of inertia of the drop}
\begin{figure}\centering
\includegraphics[width=\textwidth]{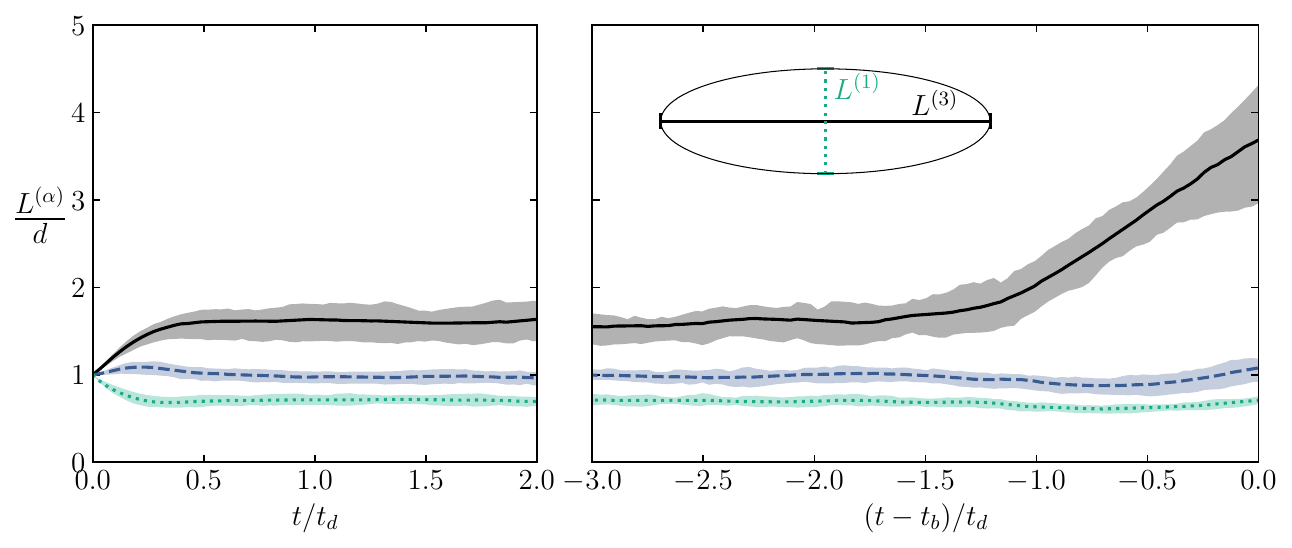}
\caption{Evolution of drop principal axes during equilibration (left panel) and breakup (right panel). We compute lengths $L^{(1)}<L^{(2)}<L^{(3)}$ (dotted green, dashed blue, solid black lines) by diagonalising the moment of inertia tensor and assuming an ellipsoidal shape. Left: Equilibration from the initial sphere at $t=0$, where the final $1.5t_d$ was omitted from each run to exclude breakup effects. Right: Deformation before breakup at $t_b$, with the first $t_d$ excluded from each run to exclude initialisation effects. The schematic illustrates the short axis $L^{(1)}$ and long axis $L^{(3)}$ of an ellipsoidal drop.}
\label{fig_axes}
\end{figure}

To quantify the deforming drop's shape, we compute the drop's moment of inertia tensor by integrating over its volume $V$:
\begin{equation}
I_{i j} = \int_V\rho(x_k x_k\delta_{ij} - x_i x_j)\,\mathrm d V
\end{equation}
and diagonalize it to obtain principal moments $I^{(3)}\leq I^{(2)}\leq I^{(1)}$ and normalized eigenvectors $\hat{\mathbf{l}}^{(3)},\hat{\mathbf{l}}^{(2)},\hat{\mathbf{l}}^{(1)}$. Assuming the drop is ellipsoidal, we calculate the lengths of its principal axes:
\begin{equation}
L^{(1)}=\sqrt{\frac{5}{2 \rho V}\left(I^{(2)}+I^{(3)}-I^{(1)}\right)},
\end{equation}
\begin{equation}
L^{(2)}=\sqrt{\frac{5}{2 \rho V}\left(I^{(3)}+I^{(1)}-I^{(2)}\right)},
\end{equation}
\begin{equation}
L^{(3)}=\sqrt{\frac{5}{2 \rho V}\left(I^{(1)}+I^{(2)}-I^{(3)}\right)}.
\end{equation}

\add{2.8}~In three of the 200 cases studied, the drop elongated to span the entire simulation domain in one of the three triperiodic directions. Data from these events were excluded from the axis-based analyses (Figs.~\ref{fig_axes}, \ref{fig_align}, and \ref{fig_delay}) presented in this paper. The left panel of Fig.~\ref{fig_axes} shows the evolution of drop axes during equilibration. Within one eddy turnover time $t_d$, drops reach a statistically steady elongated shape with $L^{(3)} > d > L^{(1)}$. The right panel shows the principal axis lengths before breakup. As with the drop area, the long axis $L^{(3)}$ grows dramatically during the final $1.5t_d$ before fragmentation, reaching approximately $3.68d$ at breakup.

\subsection{Alignment of the drop with the straining flow}
\begin{figure}\centering
\includegraphics[width=\textwidth]{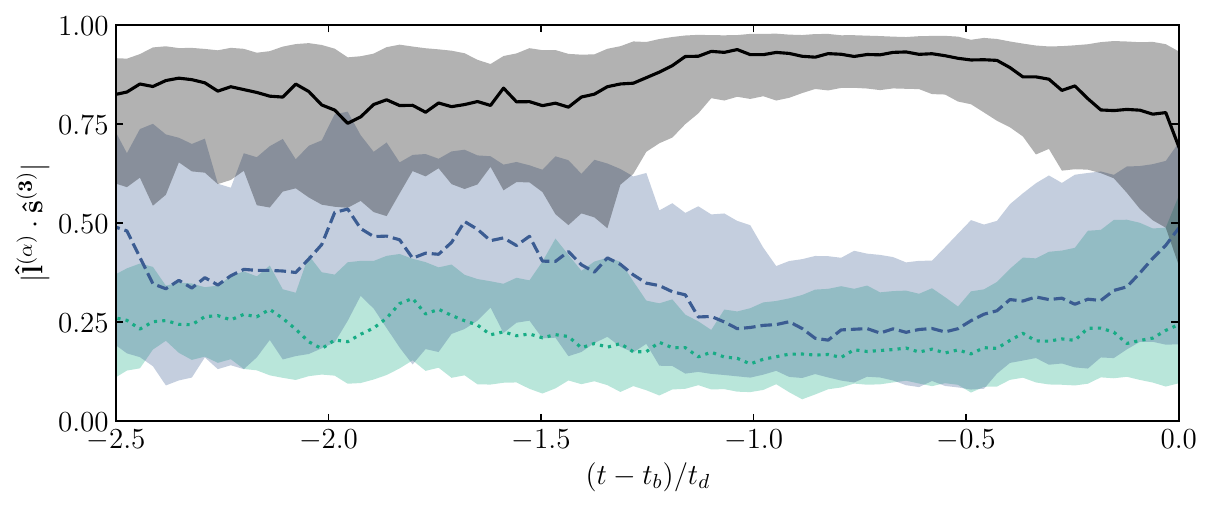}
\caption{Alignment between drop principal axes and the flow extension direction in the lead-up to drop breakup. We measure alignment using $|\hat{\mathbf{l}}^{(\alpha)} \cdot \hat{\mathbf{s}}^{(3)}|$ for each principal axis (green dotted: $\alpha=1$, blue dashed: $\alpha=2$, black solid: $\alpha=3$), where perfect alignment gives unity and perpendicularity gives zero. Random orientation would yield a median value of $0.5$. The first \add{2.11}$t_d$ is omitted from each run to exclude initialisation effects. Lines show median values with interquartile ranges shaded.}
\label{fig_align}
\end{figure}

At any given moment, the flow around the drop has a principal extensional direction $\hat{\mathbf{s}}^{(3)}$ along which the extensional strain rate is maximum. Figure~\ref{fig_align} shows how strongly the drop's principal axes align with the extensional direction using the dot product $|\hat{\mathbf{l}}^{(\alpha)} \cdot \hat{\mathbf{s}}^{(3)}|$, where we take the absolute value because the sign of the eigenvector is degenerate for symmetric tensors $S_{ij}$ and $I_{ij}$. When the dot product is unity, the vectors are parallel; when zero, they are perpendicular; and if the two vectors were uncorrelated, the median value of $|\hat{\mathbf{l}}^{(\alpha)} \cdot \hat{\mathbf{s}}^{(3)}|$ would be $0.5$. 

The data in Fig.~\ref{fig_align} show preferential alignment: the drop's long axis $\hat{\mathbf{l}}^{(3)}$ tends to align parallel to the extensional direction $\hat{\mathbf{s}}^{(3)}$, while the shorter axes $\hat{\mathbf{l}}^{(1)}$ and $\hat{\mathbf{l}}^{(2)}$ tend \add{3.3}to be perpendicular to the extensional direction. This agrees with~\textcite{masuk21orientational} 's measurements of strain around bubbles in turbulence. Furthermore, Fig.~\ref{fig_align} shows that alignment peaks approximately one eddy turnover time $t_d$ before breakup. The correlation $|\hat{\mathbf{l}}^{(3)} \cdot \hat{\mathbf{s}}^{(3)}|$ reaches $0.938$, corresponding to a separation angle of only \add{2.12}$20.3^\circ$, while $|\hat{\mathbf{l}}^{(2)} \cdot \hat{\mathbf{s}}^{(3)}|$ drops to $0.204$ (separation angle $78.2^\circ$, nearly perpendicular). This tight alignment demonstrates that the high-intensity strain events identified in Fig.~\ref{fig_strain} cause the drop elongation observed in Fig.~\ref{fig_axes}. The drop responds to high-intensity strain events by elongating in the direction of the flow extension.

\subsection{Temporal correlation of the drop with the straining flow}
\begin{figure}\centering
\includegraphics[width=\textwidth]{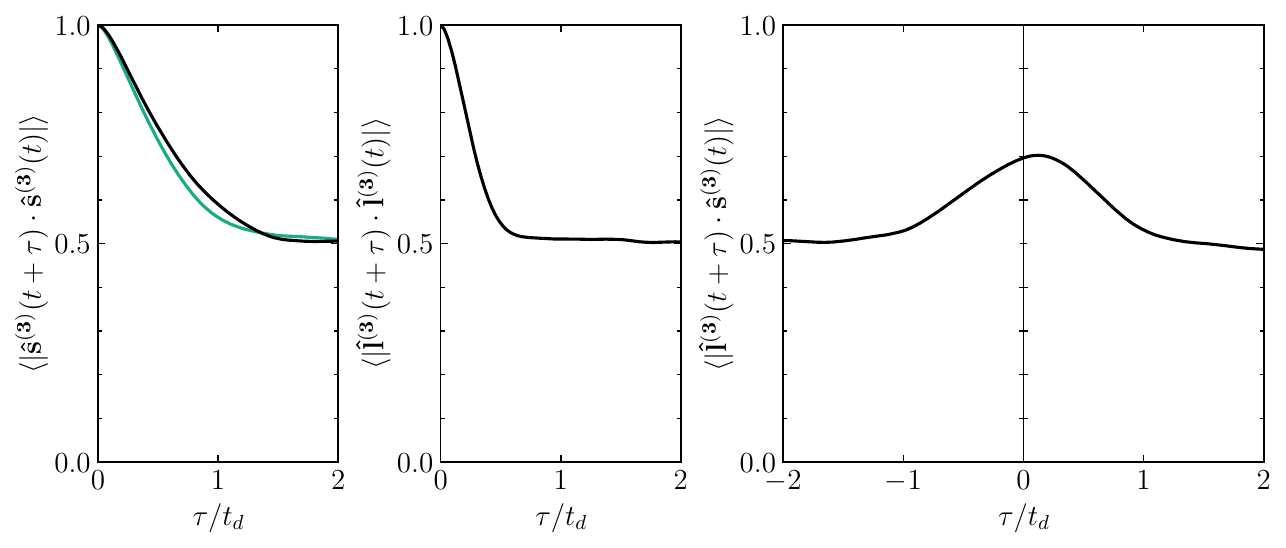}
\caption{Temporal correlations of strain and drop orientation.
Left: Autocorrelation of the flow extensional direction $\hat{\mathbf{s}}^{(3)}$; the black line corresponds to the flow around a drop, and the green line to the single-phase flow.
Middle: Autocorrelation of the drop’s long-axis direction $\hat{\mathbf{l}}^{(3)}$.
Right: Cross-correlation between the drop long axis $\hat{\mathbf{l}}^{(3)}$ and the extensional direction $\hat{\mathbf{s}}^{(3)}$ in the surrounding flow.}
\label{fig_delay}
\end{figure}

The vectors $\hat{\mathbf{s}}^{(3)}$ and $\hat{\mathbf{l}}^{(3)}$ continuously reorient in time. Figure~\ref{fig_delay} quantifies how rapidly reorientation occurs using the correlation function $\langle|\hat{\mathbf{l}}^{(3)}(t+\tau)\cdot\hat{\mathbf{s}}^{(3)}(t)|\rangle$, where $\tau$ is the time delay and angled brackets denote averages over both the ensemble and time $t$.

\add{3.4}The left panel shows the autocorrelation 
$\langle|\hat{\mathbf{s}}^{(3)}(t+\tau)\cdot\hat{\mathbf{s}}^{(3)}(t)|\rangle$ 
of the extensional strain direction, which relaxes to $0.5$ within approximately two eddy turnover times. The corresponding correlation time—defined as the area under the peak divided by its height—is $1.24\,t_d$. \add{1.1}The autocorrelation in the single-phase flow is nearly identical, indicating that the presence of the drop has a negligible influence on the large-scale strain dynamics of the surrounding flow.

The middle panel presents the autocorrelation $\langle|\hat{\mathbf{l}}^{(3)}(t+\tau)\cdot\hat{\mathbf{l}}^{(3)}(t)|\rangle$ of the drop’s long-axis direction. This quantity decorrelates more rapidly than the strain, it reverts to $0.5$ within one eddy turnover time, and has a correlation time of \add{2.14}$0.589\, t_d = 0.477\, t_\sigma$, where we have also expressed this timescale in terms of the capillary time $t_\sigma$, as the reorientation of the drop's axis is a process mediated by surface tension.

The right panel shows the cross-correlation between the drop's long axis and the flow's extensional direction. Its correlation time is $1.46\,t_d=1.18\,t_\sigma$, longer than that of either individual vector, indicating that the two reorient together. The peak occurs at a delay of $0.122\,t_d=0.0989\,t_\sigma$, corresponding to the characteristic time for the drop to adjust its shape to changes in the external flow. \add{2.13}We also observe non-zero correlation for negative delays ($\tau<0$), which may indicate weak two-way coupling whereby a deformed drop locally influences the surrounding strain field. More likely, however, this reflects the finite autocorrelation times of both vectors, since correlated signals naturally produce non-zero cross-correlation at negative lags even in the absence of causal feedback. The peak is asymmetric, with a steeper decay than growth, suggesting a faster loss of alignment than its buildup. We hypothesise that this asymmetry reflects the action of surface tension, which restores the drop toward a spherical shape after deformation. Together, these results indicate a strong dynamical coupling between the drop and the turbulent flow.

\section{Conclusion}\label{sec_conclusion}
This study characterises the temporal and spatial scales of drop deformation and breakup in turbulent flows using 200 direct numerical simulations. We have systematically addressed the three motivating questions posed in the introduction:

\subsection{What are the timescales of drop deformation in turbulent flows?}

We identified three distinct timescales governing drop deformation:
\begin{enumerate}
  \item \textbf{Equilibration time:} During an initial time $t_0 \approx 1.0\,t_d$, the drops deform from their initial spherical shape to a statistically steady, deformed state.
  \item \textbf{Forcing time:} The strain-rate decorrelates over a time $1.24\,t_d$. This is the frequency at which the drop encounters new strain events in the turbulent flow.
  \item \textbf{Response time:} The drop deforms in response to the flow with a delay of $0.0989\,t_\sigma$, corresponding to the time required for the drop shape to adjust to a change in the surrounding flow.
\end{enumerate}

\subsection{What are the timescales of drop breakup in turbulent flows?}
\begin{enumerate}
  \item \textbf{Lifetime:} Following an initial equilibration time $t_0$, the number of unbroken drops decays exponentially with a rate $\kappa = 0.24/t_d$. This gives a mean lifetime of $t_0+t_d/0.24\approx5.2t_d$. This reflects the average time required for a drop to encounter a turbulent eddy with enough energy to induce breakup.
  \item \textbf{Critical deformation time:} Approximately $1.5\,t_d$ before fragmentation, the drop experiences an unusually strong extensional straining flow. During this phase, both the drop area and elongation increase rapidly as the drop stretches along the extensional direction, and finally breaks.
\end{enumerate}
These observations suggest that, although breakup times are memoryless, individual breakup events involve a well-defined sequence of dynamical changes leading up to fragmentation. We express all timescales here in terms of the eddy turnover time $t_d$, except for the response time, which we give in terms of the capillary time $t_\sigma$. This reflects our hypothesis that most timescales are governed by turbulent flow statistics, while the response time is primarily controlled by surface tension. Testing this hypothesis will require parametric studies over a range of Weber numbers.

\subsection{Which flow structures trigger drop breakup?}
Our results show that breakup is preceded by intense extensional straining in the surrounding turbulent flow. In the period leading up to breakup, drops align closely with the principal extensional strain direction. Drops elongate until the major axis exceeds $L^{(3)} = 3.68d$, at which breakup occurs. We hypothesise a two-stage breakup mechanism: turbulent straining first stretches the drop beyond a critical deformation, after which a surface-tension-driven instability completes the fragmentation process.

Our findings pave the way for accurate reduced-order models of drop breakup in turbulence. The drop area and principal axis lengths may serve as dynamical variables in such a model. While our results characterise the mechanisms active at this Weber number, the study of a single case does not allow us to establish scaling with inertial or capillary times. Future work varying the ratio of inertial to capillary times (i.e., the Weber number) will be necessary to disentangle these processes and test how characteristic times and breakup mechanisms depend on flow and material parameters.

\section{Acknowledgements}
This work was supported in part by the European Research Council under the Caust grant ERC-AdG-101018287. We are grateful to Javier Jiménez and other organisers of the 2025 Madrid Turbulence Workshop for providing us with a pleasant environment for work and discussion.

\section{Data availability statement}
The data and post-processing code used in this study is available at~\textcite{cannon25strainbox}.

\printbibliography
\end{document}